\documentclass[aps,preprint,notitlepage,superscriptaddress,amsmath,amssymb,floatfix,longbibliography,nofootinbib]{revtex4-1}
\usepackage{graphicx,type1cm}
\usepackage[pdfusetitle,colorlinks=true,linkcolor=blue,citecolor=blue,urlcolor=blue,pdfencoding=auto,psdextra]{hyperref}
\usepackage[section]{placeins}
\usepackage{enumitem}

\begin{document}
\title{\mdseries Field Smearing Is All You Need: \\
From $\phi^4$ to the 3D Ising CFT via Hamiltonian Truncation on the Sphere}
\author{Yin-Chen He}
\affiliation{Perimeter Institute for Theoretical Physics, Waterloo, Ontario N2L 2Y5, Canada}

\begin{abstract}
Inspired by the fuzzy sphere approach to 3D CFTs, we introduce a new method called \emph{field-smeared double-scaling Hamiltonian truncation} and apply it to $\phi^4$ theory on $S^2\times\mathbb R$.
Field smearing introduces a smooth UV cutoff in addition to the energy cutoff of Hamiltonian truncation.
The key is to keep these two cutoffs locked together by a power law as we take them to infinity.
Even at modest cutoffs, this simple prescription reproduces conformal data of the 3D Ising CFT with accuracy comparable to that of state-of-the-art fuzzy sphere calculations at similar Hilbert space dimensions.
For example, our best results for the four lowest scalar primaries are $(\Delta_\sigma,\Delta_\varepsilon,\Delta_{\varepsilon'},\Delta_{\sigma'})=(0.518600,1.412647,3.830634,5.291665)$.
All four agree with the conformal bootstrap values $(0.518149,1.412625,3.829610,5.289986)$ to within $0.09\%$, even though our microscopic couplings are determined self-consistently without using any Ising data as input.
We expect our method to provide a powerful numerical tool for studying a wide class of strongly coupled continuum QFTs.
Our construction may even offer a simple, mathematically rigorous way to define such QFTs nonperturbatively from a sequence of finite matrices, without introducing divergent counterterms explicitly.
\end{abstract}

\vbox{\maketitle}
\tableofcontents

\section{Introduction}
Scalar $\phi^4$ theory is one of the simplest interacting quantum field theories (QFTs) and often the first one we encounter in a textbook. Its Hamiltonian density differs from that of a free scalar by just one term, $\phi^4$.
\begin{equation}
 \mathcal H=\frac{\pi^2}{2}+\frac{|\nabla\phi|^2}{2}
 +\frac{m_0^2}{2}\phi^2+\frac{\lambda_0}{4!}\phi^4,
 \qquad \lambda_0>0 .
 \label{eq:phi4}
\end{equation}
In $2+1$ dimensions, tuning $m_0^2$ to the $\mathbb Z_2$ transition leads to the strongly coupled Wilson--Fisher fixed point, which is believed to govern the critical behavior of the 3D Ising model.
Indeed, the critical exponents obtained from $\phi^4$ theory using the $4-\epsilon$ expansion~\cite{Wilson1972Critical,Kompaniets2017Minimally} and lattice Monte Carlo simulations~\cite{Hasenbusch1999A} agree well with the 3D Ising values~\cite{Kos2016Precision,Ferrenberg2018Pushing}.

A complementary approach to studying the 3D Ising transition exploits the conformal symmetry long conjectured to emerge at criticality~\cite{Polyakov1970Conformal}.
The conformal bootstrap~\cite{Poland2019The,Rychkov2024New} has yielded exceptionally precise estimates of both scaling dimensions and operator product expansion (OPE) coefficients~\cite{ElShowk2012Solving,Kos2016Precision,SimmonsDuffin2017The,Chang2025Bootstrapping,Chang2026Spectra}.
Conformal symmetry also allows us to determine scaling dimensions by diagonalizing the Hamiltonian on a sphere.
Consider a $d$-dimensional conformal field theory (CFT) on the cylinder $S^{d-1}\times\mathbb R$, where the spatial sphere has radius $R$.
By the state--operator correspondence, the excitation energies in units of $1/R$ are precisely the scaling dimensions of local operators.

The fuzzy sphere approach~\cite{Zhu2023Uncovering,He2026A} has exploited this correspondence with remarkable success~\cite{%
Hu2023Operator,Han2023Conformal,Lauchli2025Exact,Fardelli2025Constructing,Fan2024Note,Fardelli2026Improving,Hu2025Entropic,Zhou2026Advancing,Wiese2026Locating,Fardelli20263d,%
He2025Free,Eck20263d,Mizohata2026MatrixVector,Voinea2025Regularizing,Taylor2026Conformal,%
Zhou2024SO5,Zhou20253D,Huffman2026Generalizing,Stocker2026Deconfined,%
Han2024Conformal,Dey2026Conformal,Guo2026ON,Zhou2026Free,Voinea2026Critical,Tang2026Emergence,%
Fan2026Simulating,ArguelloCruz2026YangLee,EliasMiro2025Flowing,%
Zhou2025Studying,Dedushenko2024Ising,Feng2026Studying,%
Hu2024Solving,Zhou2024The,Cuomo2024Impurities,Sarma2026Fortuitous,Yang2026SymmetryBreaking,Cheng2026Spontaneous,Qian2026Monodromy,Tang2026Monodromy,Tang2026Accessing,Lee2026Monodromy,Jin2026The,Zhou2026ChernSimonsMatter,Zhou2025FuzzifiED}.
For the 3D Ising CFT, it has resolved conformal towers with high accuracy even in very small systems~\cite{Zhu2023Uncovering} and identified roughly 100 bulk primaries~\cite{Zhou2026Advancing}. It has also yielded new results for boundary and defect CFTs~\cite{Zhou2025Studying,Dedushenko2024Ising,Feng2026Studying,Hu2024Solving,Zhou2024The,Cuomo2024Impurities,Sarma2026Fortuitous,Yang2026SymmetryBreaking,Cheng2026Spontaneous,Qian2026Monodromy,Tang2026Monodromy,Tang2026Accessing,Lee2026Monodromy,Jin2026The} and Chern--Simons--matter CFTs~\cite{Zhou2026ChernSimonsMatter}.
The state--operator correspondence has also proved useful for spin models on lattices based on Platonic solids~\cite{Lao20233D,Sui20263D,Voller2026Spectral,Wu2026Icosahedral}.
For $\phi^4$ theory itself, lattice Monte Carlo simulations on $\mathbb R\times S^2$ have yielded Ising scaling dimensions and ratios of OPE coefficients~\cite{Brower2021Radial,Ayyar2024Operator}.
It is then natural to ask whether we can obtain the 3D Ising spectrum directly by diagonalizing the $\phi^4$ Hamiltonian on $S^2$~\cite{Hogervorst2015Truncated}.

We can get surprisingly far with what we learned in our first QFT lecture: a
free scalar field is a collection of harmonic oscillators.
\begin{equation}
 \phi(\mathbf{x})=\frac{1}{R}\sum_{\ell=0}^{\infty}\sum_{m=-\ell}^{\ell}
 \frac{a_{\ell m}+(-1)^m a^\dagger_{\ell,-m}}{\sqrt{2\omega_\ell}}\,Y_{\ell m}(\Omega),
 \qquad
 \omega_\ell=\frac{\ell+\tfrac12}{R}.
 \label{eq:free}
\end{equation}
There is one oscillator for each spherical harmonic $Y_{\ell m}$.\footnote{We use the conventions $Y_{00}=1$ and $Y_{\ell m}^*=(-1)^m Y_{\ell,-m}$.}
Here we have expanded a conformally coupled scalar at fixed time on a sphere of radius $R$. The angles $\Omega=(\theta,\varphi)$ specify the point $\mathbf{x}$ on the sphere. The annihilation and creation operators obey $[a_{\ell m},a^\dagger_{\ell' m'}]=\delta_{\ell\ell'}\delta_{mm'}$.

Acting on the free vacuum $\lvert 0_{\rm f} \rangle$ with the creation operators $a^\dagger_{\ell m}$ gives a basis of Fock space labeled by the occupation numbers $n_{\ell m}$,
\begin{equation}
 \lvert \{n_{\ell m}\} \rangle=
 \prod_{\ell,m}\frac{(a^\dagger_{\ell m})^{n_{\ell m}}}{\sqrt{n_{\ell m}!}}\,\lvert 0_{\rm f} \rangle,
 \qquad E_{\rm free}=\sum_{\ell,m}\omega_\ell n_{\ell m}.
 \label{eq:fock}
\end{equation}
Since we are interested in the CFT spectrum, we simply set $R=1$. By the state--operator correspondence, we can then read off the scaling dimensions of the free scalar CFT directly from Eq.~\eqref{eq:fock}.\footnote{The one-particle states $a^\dagger_{\ell m}\lvert 0_{\rm f} \rangle$ form the entire conformal tower of $\phi$, with $\Delta=\omega_\ell=\ell+\tfrac12$.
The $\ell=0$ state corresponds to the primary $\phi$ ($\Delta=\tfrac12$) and the three $\ell=1$ states to its first descendants $\partial_\mu\phi$ ($\Delta=\tfrac32$).
Placing $n$ particles in the $\ell=0$ mode gives the normal-ordered primary $\phi^n$ of dimension $n/2$.}

Conceptually, we need only diagonalize the $\phi^4$ Hamiltonian in this Fock basis. Its matrix elements follow directly from Eq.~\eqref{eq:free},
\begin{equation}
 \langle f \lvert H \rvert i \rangle=E_{\rm free}(i)\,\delta_{fi}
 +\int\frac{\mathrm{d}\Omega}{4\pi}
 \left\langle f\left|\frac{\delta m^2}{2}{:}\phi^2{:}+\frac{\lambda}{4!}{:}\phi^4{:}\right|i\right\rangle .
 \label{eq:fock-matrix}
\end{equation}
Here $\delta m^2$ is the shift in mass squared from the conformal value and $\lambda$ is the quartic coupling. We normal order with respect to the free vacuum.
In practice, however, we cannot diagonalize the full matrix numerically because the Fock space is infinite-dimensional. There are infinitely many angular momentum modes, and each can hold any number of bosons.

A natural idea, known as \emph{Hamiltonian truncation}~\cite{Hogervorst2015Truncated,Yurov1990Truncated}, is to truncate the Fock space to states with total free energy $E_{\rm free}\le W$, diagonalize the Hamiltonian in the truncated space, and study the spectrum at finite $W$ and examine whether it converges as the cutoff $W$ approaches infinity. Since $\omega_\ell=\ell+\tfrac12$, this single cutoff limits both the number of available modes and the occupation of each mode, leaving us with a finite-dimensional Hilbert space.

But do we recover the spectrum of the original QFT as $W\to\infty$?
In a quantum mechanical system free of ultraviolet (UV) divergences, the answer seems obvious. We expect the effect of the discarded states on the low-lying spectrum to vanish as we raise $W$. In QFT, however, the notorious UV divergences can make even low-energy observables sensitive to the details of the truncation.

Truncating the Hilbert space by \emph{total} energy is a nonlocal operation because adding a distant particle would reduce the effective energy cutoff for local excitations~\cite{Hogervorst2015Truncated}. This nonlocality can spoil otherwise exact cancellations.
First, a UV-divergent contribution that would shift all levels equally can become state dependent~\cite{Hogervorst2015Truncated}, leaving a finite error in energy gaps even as $W\to\infty$~\cite{EliasMiro2020Exploring}.
Second, truncation itself can generate new UV divergences that do not arise in the untruncated QFT~\cite{EliasMiro2020Exploring,EliasMiro2022Hamiltonian}.

Fortunately, neither problem arises in two-dimensional $\phi^4$ theory, where normal ordering removes all UV divergences. Near criticality, Hamiltonian truncation on a circle yields a low-lying spectrum consistent with the 2D Ising CFT~\cite{Rychkov2015Hamiltonian,Bajnok2016Truncated,EliasMiro2017NLO}.
Normal ordering also suffices in $d=2.5$ dimensions, where the lowest scalar gaps on the sphere show similar agreement~\cite{Hogervorst2015Truncated}.\footnote{To reduce truncation errors at finite $W$, the authors added both local and nonlocal counterterms.}
In three-dimensional $\phi^4$ theory, by contrast, UV divergences persist in both the vacuum energy and the mass despite normal ordering. Even after mass renormalization, the nonlocality of Hamiltonian truncation can leave finite errors in energy gaps as $W\to\infty$ and generate new UV divergences~\cite{EliasMiro2020Exploring}.

One way to address both problems is to introduce nonlocal counterterms, which can be derived systematically from an effective Hamiltonian~\cite{EliasMiro2023Effective}.
In $\phi^4$ theory on a torus, for example, the mass gap computed with state-dependent counterterms provided numerical evidence for weak--strong duality~\cite{EliasMiro2020Exploring}.
A nonperturbative analogue of these counterterms has also been used to study the long-range Ising model on $S^2$~\cite{Zheng2026The}.
To our knowledge, however, no one has yet obtained the low-lying spectrum of the 3D Ising CFT by applying Hamiltonian truncation to local $\phi^4$ theory on $S^2$.

On the fuzzy sphere, the low-lying energy levels at the 3D Ising transition fall neatly into conformal towers even in small systems~\cite{Zhu2023Uncovering}.
A closer look reveals a striking resemblance between the fuzzy sphere Ising model and $\phi^4$ theory in a truncated Fock space.
Although the fuzzy sphere model is built from fermions in the lowest Landau level, its collective spin modes behave like deformed harmonic oscillators~\cite{He2025Free,Eck20263d}.
Treating the field-polarized state as our oscillator vacuum, we can build up the Hilbert space by repeatedly applying spin-flip density operators.
These spin-flip operators obey the harmonic oscillator algebra in the dilute, long-wavelength limit.
The finite number of Landau orbitals limits the available modes, while the Pauli exclusion principle for the underlying fermions constrains the mode occupations.
This resemblance suggests that the fuzzy sphere can teach us how to truncate $\phi^4$ theory so that the Ising conformal towers emerge.

The fuzzy sphere avoids the UV divergences that complicate Hamiltonian truncation in three-dimensional $\phi^4$ theory~\cite{Hogervorst2015Truncated,EliasMiro2020Exploring}.
One might suspect that the deformation of the harmonic oscillator algebra removes these divergences~\cite{He2025Free,Eck20263d} and thus explains the success of the fuzzy sphere.
However, a recent study of $\phi^4$ theory on $S^2$~\cite{Zou2026Efficient} using continuous tensor network states~\cite{Tilloy2019Continuous} produces accurate Ising conformal data and leads us to reconsider this explanation.
What the two approaches have in common is \emph{field smearing}.
On the fuzzy sphere, projection onto the lowest Landau level effectively smears the spin densities~\cite{He2025Free}.
In the continuous tensor network calculation~\cite{Zou2026Efficient}, the scalar field entering the interaction is smeared explicitly.
This observation motivates us to test how accurately Hamiltonian truncation with field smearing alone can reproduce the 3D Ising conformal data.

Inspired by the fuzzy sphere Ising model, we design a Hamiltonian truncation scheme for $\phi^4$ theory on $S^2$ that combines field smearing with double scaling.
The first step is to smear the field $\phi$ in Eq.~\eqref{eq:fock-matrix} according to
\begin{equation}
 \phi(\mathbf{x})\ \longrightarrow\ \Phi(\mathbf{x})
 =\sum_{\ell,m}e^{-\ell(\ell+1)/(2\kappa^2)}
 \frac{a_{\ell m}+(-1)^m a^\dagger_{\ell,-m}}{\sqrt{2\omega_\ell}}\,Y_{\ell m}(\Omega).
 \label{eq:heat}
\end{equation}
This form of heat-kernel smearing appears naturally in the fuzzy sphere model~\cite{He2025Free,Mizohata2026MatrixVector}\footnote{The smearing factor for each spin density is a normalized Wigner $3j$ symbol, $\sqrt{N}\left(\begin{smallmatrix}s&s&\ell\\s&-s&0\end{smallmatrix}\right)\simeq e^{-\ell(\ell+1)/(2N)}$ at large $N=2s+1$.}
and has also been used to regulate interactions in other field theories~\cite{Denk2004Towards,Erman2013A}.
The heat kernel exponentially suppresses modes with $\ell\gg\nobreak\kappa$ while leaving those with $\ell\ll\nobreak\kappa$ nearly unchanged.\footnote{The continuous tensor network calculation~\cite{Zou2026Efficient} uses a smearing factor with an $\ell^{-2}$ power-law tail.}
It thus serves as a smooth UV regulator for the QFT.
The smearing scale $\kappa$ sets the momentum cutoff, while $W$ limits the total free energy of the states we retain.
As $\kappa\to\infty$, we recover the original field $\phi$.

The idea of a separate UV regulator for Hamiltonian truncation is not new~\cite{EliasMiro2020Exploring}, and early work on spherical field theory~\cite{Lee1999Renormalization,Salwen1999The} already combined field smearing at a fixed scale with Hilbert space truncation.
One would typically think of $\kappa$ and $W$ as independent cutoffs to be removed in succession, first $W\to\infty$ at fixed $\kappa$ and then $\kappa\to\infty$.
This is computationally demanding because each value of $\kappa$ requires a separate extrapolation in $W$ from data at $W\gg\kappa$~\cite{EliasMiro2020Exploring}.

On the fuzzy sphere~\cite{Zhu2023Uncovering,He2025Free}, however, the smearing scale automatically grows as $\sqrt{N}$, where $N$ is the number of Landau orbitals.
This suggests the following double-scaling limit for Hamiltonian truncation
\begin{equation}
 \kappa=\rho\sqrt{W},\qquad W\to\infty\quad\text{with }\rho>0\text{ fixed}.
 \label{eq:double-scaling}
\end{equation}
We call this approach \emph{field-smeared double-scaling Hamiltonian truncation}.
Even at modest values of $W$, this approach reproduces the low-lying conformal towers, leading scalar OPE coefficients, and two-point function of the 3D Ising CFT with accuracy comparable to that of the fuzzy sphere approach~\cite{Zhu2023Uncovering,Hu2023Operator,Han2023Conformal}.
Remarkably, apart from normal ordering, we introduce no counterterms, local or nonlocal.

\section{Field-smeared double-scaling Hamiltonian truncation}\label{sec:results}
We start by formally defining field-smeared double-scaling Hamiltonian truncation.
For $\phi^4$ theory on the unit sphere, the smeared Hamiltonian is
\begin{equation}
 \begin{aligned}
 H&=\sum_{\ell,m}\omega_\ell a^\dagger_{\ell m}a_{\ell m}
 +\int\frac{\mathrm{d}\Omega}{4\pi}
 \left(\frac{\kappa^2 r}{2}{:}\Phi^2{:}+\frac{\kappa g}{4!}{:}\Phi^4{:}\right),
 \qquad \omega_\ell=\ell+\tfrac12,\\
 \Phi(\mathbf{x})&=\sum_{\ell,m}e^{-\ell(\ell+1)/(2\kappa^2)}
 \frac{a_{\ell m}+(-1)^m a^\dagger_{\ell,-m}}{\sqrt{2\omega_\ell}}\,Y_{\ell m}(\Omega).
 \end{aligned}
 \label{eq:ham}
\end{equation}
In three spacetime dimensions, the mass-squared shift $\delta m^2$ and the quartic coupling $\lambda$ in Eq.~\eqref{eq:fock-matrix} have mass dimensions two and one, respectively.
Naturally, the smearing scale $\kappa$ sets the unit of momentum, giving the dimensionless bare couplings $r=\delta m^2/\kappa^2$ and $g=\lambda/\kappa$.
We normal order $\Phi^2$ and $\Phi^4$ with respect to the free vacuum, then truncate the Fock space,
\begin{equation}
 H_W=\mathsf{P}_W H\mathsf{P}_W,\qquad
 \mathsf{P}_W=\sum_{i:\,E_{\rm free}(i)\le W}\lvert i \rangle\langle i\rvert,\qquad
 \kappa=\rho\sqrt{W}.
 \label{eq:truncation}
\end{equation}
Here $\mathsf{P}_W$ projects onto the Fock states $\lvert i \rangle$ with total free energy $E_{\rm free}(i)=\sum_{\ell,m}\omega_\ell n_{\ell m}^{(i)}\le W$.
At any finite $W$, $H_W$ thus defines a quantum mechanical system with a finite-dimensional Hilbert space.
The dimensionless regulator parameter $\rho>0$ sets the smearing scale $\kappa$ at a given $W$, with larger $\rho$ giving weaker smearing.
We hold $\rho$ fixed as we increase $W$, enlarging the Hilbert space and reducing the smearing length.
As $W\to\infty$, we simultaneously recover the unsmeared field $\phi$ and the full free Fock space.

We conjecture that one can reach the 3D Ising CFT as $W\to\infty$ while keeping both dimensionless bare couplings $r$ and $g$ finite.
We expect a critical line $r=r_{\rm crit}(g)$ over a range of positive values of $g$.
For each fixed $g$ in this range, tuning $r$ alone should suffice to reach the same CFT.
Changing $\rho$ may shift the critical line, but we expect the infrared physics at criticality to be independent of $\rho$.
Here we focus on selected points in the $(r,g)$ plane, leaving a more detailed study of this conjecture to future work.

\subsection{3D Ising conformal tower}

\begin{figure}
  \centering
  \includegraphics[width=.94\linewidth]{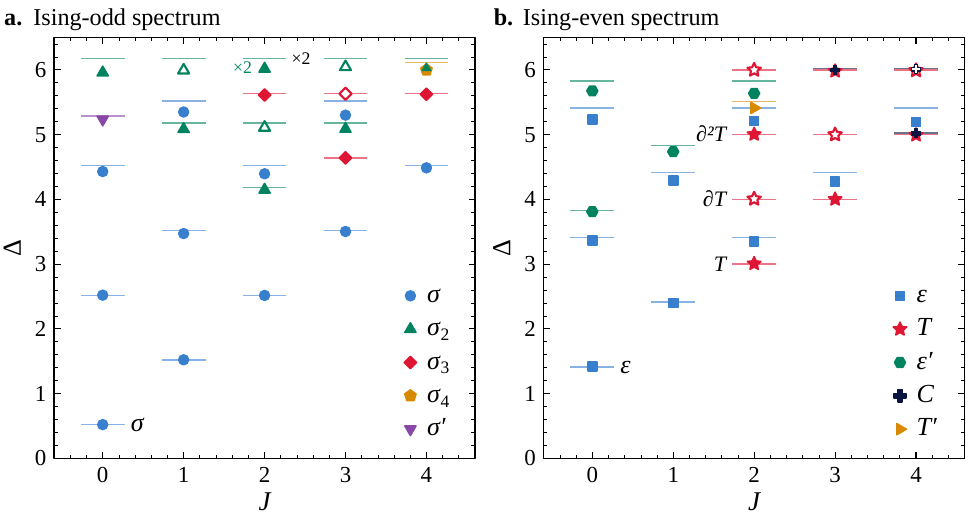}
  \caption{Spectrum of $H_W$ at $W=30$ and $\rho=0.8$ matched to 53 Ising CFT states with $0<\Delta^{\rm ref}<6.2$ and $J\le4$. Symbol shapes label candidate conformal families. Filled and open symbols denote $\eta=+1$ and $-1$, respectively. The horizontal bars show the reference scaling dimensions~\cite{Chang2026Spectra}. Some symbols overlap near $\Delta=5$ and $6$. In (a), $\times 2$ marks the two $J=2$ descendants of $\sigma_2$ at level two and their common CFT dimension.}
  \label{fig:spectrum}
\end{figure}

We first show that the 3D Ising conformal towers emerge clearly even at modest $W$.
Figure~\ref{fig:spectrum} shows the raw (rescaled) energy spectrum at $W=30$, $\rho=0.8$, and $(r,g)=(0.119594,1.290398)$.\footnote{At $W=30$, the Hilbert space has dimension $3{,}157{,}595{,}452$. For $J=0,1,2,3,4$, the largest blocks (Ising-even, $\eta=+1$) have dimensions $492{,}633$, $1{,}404{,}013$, $2{,}255{,}057$, $2{,}980{,}340$, and $3{,}579{,}038$, respectively.}
We diagonalize $H_W$ at fixed angular momentum $J$, $\mathbb Z_2$ Ising parity and spatial parity $\eta=(-1)^J\mathcal P$, where $\mathcal P$ is the inversion eigenvalue.
We rescale the spectrum so that $\Delta_{\Box\sigma}-\Delta_\sigma=2$, where $\sigma$ and $\Box\sigma\equiv\partial^2\sigma$ denote the two lowest $\mathbb Z_2$-odd scalars.
At first sight, the agreement with the 3D Ising CFT is as striking as that seen on the fuzzy sphere~\cite{Zhu2023Uncovering}.
For $J\le4$, the relative root-mean-square (RMS) error in the scaling dimensions is $0.93\%$ for the 10 lowest primaries (Table~\ref{tab:prim}) and $1.88\%$ for the 53 lowest excited states of the Ising CFT (Fig.~\ref{fig:spectrum}).\footnote{In Fig.~\ref{fig:spectrum}, we match levels by energy within each symmetry sector, but nearly degenerate states can mix.}

\begin{table}[t]
\centering
\caption{Primary scaling dimensions $\Delta$ at $W=30$, $\rho=0.8$, and $(r,g)=(0.119594,1.290398)$. We use conformal generators~\cite{Fardelli2025Constructing,Fardelli2026Improving} to resolve the mixing of $\sigma_2$, $\sigma_3$, $C$, $T'$ and $\sigma_4$ with nearby descendants. Errors are relative to the conformal bootstrap values~\cite{Chang2026Spectra}. By tuning two additional couplings, we achieve even higher overall accuracy, as shown in Table~\ref{tab:h4-prim}.}
\label{tab:prim}
\small
\begin{tabular*}{.86\linewidth}{@{\extracolsep{\fill}}lrrrrr@{\%}}
\hline\hline
Primary & $J$ & $\zeta$ & $\Delta$ & $\Delta^{\rm ref}$ & \multicolumn{1}{r@{}}{Error} \\
\hline
$\sigma$ & 0 & $-$ & 0.520463 & 0.518149 & $+0.45$ \\
$\varepsilon$ & 0 & $+$ & 1.419784 & 1.412625 & $+0.51$ \\
$T$ & 2 & $+$ & 3.007204 & 3.000000 & $+0.24$ \\
$\varepsilon'$ & 0 & $+$ & 3.810561 & 3.829610 & $-0.50$ \\
$\sigma_2$ & 2 & $-$ & 4.148796 & 4.180306 & $-0.75$ \\
$\sigma_3$ & 3 & $-$ & 4.641904 & 4.637956 & $+0.09$ \\
$C$ & 4 & $+$ & 5.019593 & 5.022622 & $-0.06$ \\
$\sigma'$ & 0 & $-$ & 5.235379 & 5.289986 & $-1.03$ \\
$T'$ & 2 & $+$ & 5.413803 & 5.509343 & $-1.73$ \\
$\sigma_4$ & 4 & $-$ & 6.002323 & 6.112661 & $-1.81$ \\
\hline\hline
\end{tabular*}
\end{table}

We determine $(r,g)$ at each $W$ from self-consistency conditions imposed by conformal symmetry.
Earlier fuzzy sphere studies~\cite{Zhu2023Uncovering,Zhou2026ChernSimonsMatter,Zhou20253D,Lauchli2025Exact,Fardelli2025Constructing} used known scaling dimensions or integer spacings between primaries and descendants to tune the Hamiltonian or set the energy scale.
In contrast, we tune $(r,g)$ without imposing these integer spacings or any known scaling dimension, including $\Delta_T=3$.
Our tuning method is based on conformal generators and was originally developed to study CFTs on the fuzzy sphere~\cite{HeNDUnpublished}.
We outline the main idea here.
For each trial point $(r,g)$, we construct an ansatz for the Hermitian combination of conformal generators $\Lambda_\mu\equiv P_\mu+K_\mu$~\cite{Fardelli2025Constructing,Fan2024Note}.
Here $P_\mu$ and $K_\mu$ generate translations and special conformal transformations, respectively.
Using the rescaled Hamiltonian $D$, we reconstruct $K_\mu=(\Lambda_\mu-[D,\Lambda_\mu])/2$.
We then consider how these generators act on $\lvert 0 \rangle$, $\lvert \sigma \rangle$, and $\lvert \Box\sigma \rangle$.
We identify them with the ground state of $H_W$ and its two lowest $\mathbb Z_2$-odd scalar states, ordered by energy.
For normalized states, the conformal algebra implies
\begin{equation}
 \begin{gathered}
 \Lambda_\mu\lvert 0 \rangle=0,\qquad K_\mu\lvert \sigma \rangle=0,\qquad
 \lVert \Lambda_\mu\lvert \sigma \rangle \rVert^2=2\Delta_\sigma ,\\
 \bigl|\langle \Box\sigma \lvert P^2 \rvert \sigma \rangle\bigr|
 =\bigl|\langle \Box\sigma \lvert \Lambda^2 \rvert \sigma \rangle\bigr|
 =\sqrt{24\Delta_\sigma(\Delta_\sigma-\tfrac12)} .
 \end{gathered}
 \label{eq:generator-conditions}
\end{equation}
We tune $(r,g)$ to satisfy the first three conditions as closely as possible, with the last condition fixing the normalization of $\Lambda_\mu$.
We emphasize that we do not use the known Ising value of $\Delta_\sigma$ as input.
At each trial point $(r,g)$, we compute $\Delta_\sigma=2(\mathcal{E}_\sigma-\mathcal{E}_0)/(\mathcal{E}_{\Box\sigma}-\mathcal{E}_\sigma)$ directly from the eigenvalues of $H_W$.\footnote{This choice is inspired by the equation of motion in $\phi^4$ theory, which underlies conformal multiplet recombination~\cite{Rychkov2015The}.}
Remarkably, at $W=30$ this procedure yields $\Delta_\sigma=0.52046$, $\Delta_\varepsilon=1.41978$, and $\Delta_T=3.00720$, all within $0.51\%$ of their 3D Ising values.
The spacings to the first descendants are also close to unity, with $\Delta_{\partial\sigma}-\Delta_\sigma=1.00148$ and $\Delta_{\partial\varepsilon}-\Delta_\varepsilon=0.97638$.

\subsection{OPE coefficients and the two-point function}\label{sec:ope}

\begin{figure}
  \centering
  \includegraphics[width=.81\linewidth]{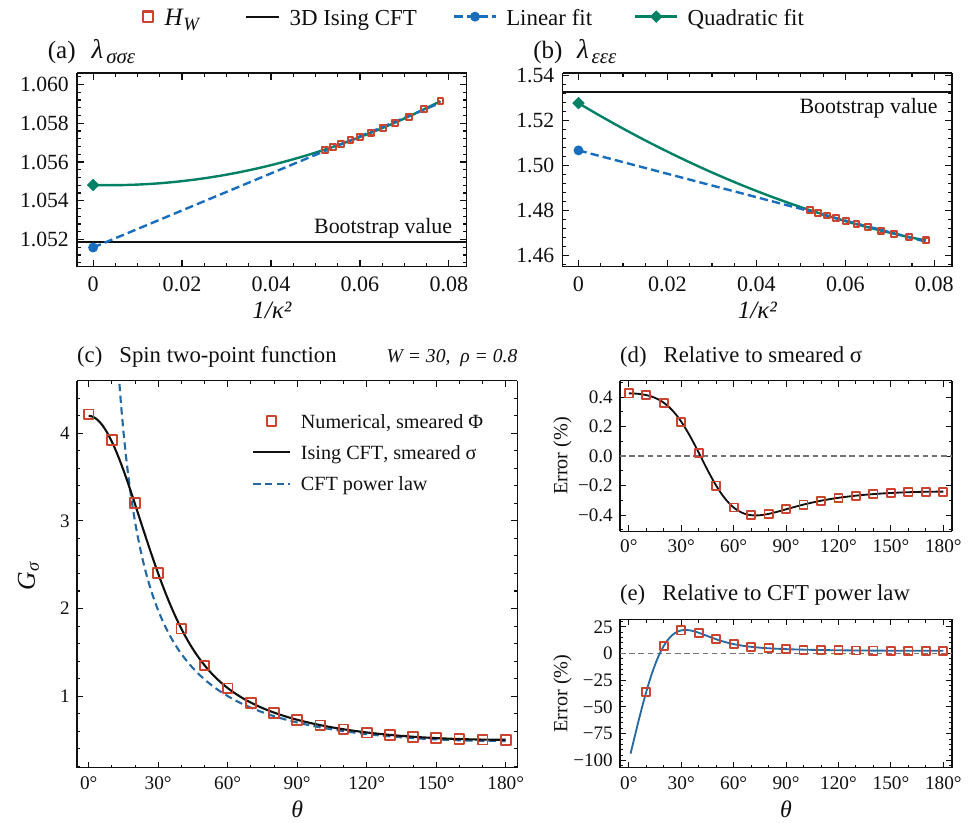}
  \caption{OPE coefficients and $\sigma$ correlator at $\rho=0.8$. (a),(b) Blue circles and green diamonds mark the intercepts of linear and quadratic fits in $1/\kappa^2$, respectively. (c) At $W=30$, we obtain $G_\sigma(\theta)$ as a continuous function of $\theta$ and plot it at $10^\circ$ intervals (red squares). The dashed blue and solid black curves show the CFT power law before and after smearing both insertions. (d),(e) Relative errors against the solid and dashed curves, respectively. CFT data from Ref.~\cite{Chang2026Spectra}.}
  \label{fig:correlator_bare}
\end{figure}

We now examine whether the wave functions of $H_W$ and local field operators on the sphere also reproduce the OPE coefficients and the two-point function of the 3D Ising CFT.
Following the fuzzy sphere calculations~\cite{Hu2023Operator,Han2023Conformal}, we use the smeared field $\Phi$ and its normal-ordered square ${:}\Phi^2{:}$ to represent $\sigma$ and $\varepsilon$, respectively.
Since $\lvert 0 \rangle$, $\lvert \sigma \rangle$, and $\lvert \varepsilon \rangle$ are all scalars, $SO(3)$ symmetry allows us to insert the fields at any point on the sphere.
We estimate the leading scalar OPE coefficients from
\[
 \widehat\lambda_{\sigma\sigma\varepsilon}=\frac{\langle \varepsilon \lvert \Phi \rvert \sigma \rangle}{\langle 0 \lvert \Phi \rvert \sigma \rangle},
 \qquad
 \widehat\lambda_{\varepsilon\varepsilon\varepsilon}=
 \frac{\langle \varepsilon \lvert {:}\Phi^2{:} \rvert \varepsilon \rangle-\langle 0 \lvert {:}\Phi^2{:} \rvert 0 \rangle}{\langle 0 \lvert {:}\Phi^2{:} \rvert \varepsilon \rangle} .
\]
At $W=30$ and $\rho=0.8$, we obtain $\widehat\lambda_{\sigma\sigma\varepsilon}=1.05662$ and $\widehat\lambda_{\varepsilon\varepsilon\varepsilon}=1.48000$.\footnote{The free scalar theory gives $\lambda_{\sigma\sigma\varepsilon}=\sqrt{2}\approx 1.41421$ and $\lambda_{\varepsilon\varepsilon\varepsilon}=2\sqrt{2}\approx 2.82843$. Our results differ substantially from both values, providing further evidence that our model flows to an interacting CFT.}
The conformal bootstrap gives $1.05185$ and $1.53244$ for the 3D Ising CFT~\cite{Chang2026Spectra}, so the relative errors are only $+0.45\%$ and $-3.42\%$, respectively.
We expect the leading corrections to arise from mixing with higher-dimensional operators.
For $20\le W\le30$ [Fig.~\ref{fig:correlator_bare}(a) and (b)], a fit to $L+A/\kappa^2$ yields $(\lambda_{\sigma\sigma\varepsilon},\lambda_{\varepsilon\varepsilon\varepsilon})=(1.05159,1.50660)$ at $\kappa=\infty$.
Including $B/\kappa^4$ gives $(1.05482,1.52758)$.

For two points $\mathbf n$ and $\mathbf n'$ separated by an angle $\theta$, we compute the normalized equal-time correlator of the smeared field $\Phi$,
\[
 G_\sigma(\theta)=
 \frac{\langle 0 \lvert \Phi(\mathbf n)\Phi(\mathbf n') \rvert 0 \rangle}
 {|\langle 0 \lvert \Phi(\mathbf n) \rvert \sigma \rangle|^2}.
\]
For the Ising CFT prediction, we smear both insertions of $\sigma$ with the same heat kernel as in Eq.~\eqref{eq:heat}.
This amounts to multiplying the $\ell$th Legendre coefficient of the CFT power law $[2\sin(\theta/2)]^{-2\Delta_\sigma}$ by $e^{-\ell(\ell+1)/\kappa^2}$.
At $W=30$ and $\rho=0.8$, $G_\sigma(\theta)$ agrees with this prediction to within $0.43\%$ at all angular separations, even at coincident points [Fig.~\ref{fig:correlator_bare}(c)--(e)].

\FloatBarrier
\subsection{Dependence on the energy cutoff and field smearing}\label{sec:cutoff}

The results at $\rho=0.8$ provide encouraging evidence that double-scaling Hamiltonian truncation can yield accurate 3D Ising data even at modest $W$.
We now examine more systematically how the low-lying spectrum depends on the two UV parameters $W$ and $\rho$.

We conjecture that for a wide range of $\rho$, perhaps for all $\rho>0$, tuning to criticality yields the same 3D Ising CFT as $W\to\infty$.
At finite $W$, however, the extracted Ising data receive two types of corrections: \emph{truncation effects} and \emph{finite-regulator effects}.
The former arise from excluding states with $E_{\rm free}>W$.
The latter arise from smearing the field over a length $1/\kappa$.
We expect these effects to be controlled primarily by $W/\kappa$ and $\kappa$, respectively.

\begin{enumerate}[leftmargin=*]
\item \emph{Truncation effect.}
When $W\gg\kappa$, smearing suppresses high-momentum modes well below the sharp cutoff on total free energy imposed by Hamiltonian truncation.
We thus expect smaller truncation effects at larger $W/\kappa$.
For $W\ll\kappa$, however, smearing barely affects the retained modes.
Taking $\kappa\to\infty$ at fixed $W$, $\delta m^2$, and $\lambda$ recovers conventional Hamiltonian truncation without smearing, where errors in energy gaps can persist as $W\to\infty$.

\item \emph{Finite regularization effect.}
Smearing introduces a length scale $1/\kappa$ that plays the role of a lattice spacing.
On the unit sphere, $\kappa$ thus measures the effective linear system size.
\end{enumerate}

At fixed $\rho$, increasing $W$ should reduce both types of corrections since $W/\kappa$ and $\kappa$ each grow as $\sqrt W$.
At fixed $W$, a smaller $\rho$ should reduce truncation effects but increase finite-size effects, so the optimal $\rho$ is unclear a priori.

To limit the impact of both effects, we focus on low-lying states.
For each $(W,\rho)$, we compute the relative RMS deviation from the Ising scaling dimensions (\emph{Ising RMS error}) for two sets of states.
The first consists of the three primaries $\sigma$, $\varepsilon$, and $T$.
The second also includes the six descendants of $\sigma$ and $\varepsilon$ through level two.

\begin{figure}
  \centering
  \includegraphics[width=.95\linewidth]{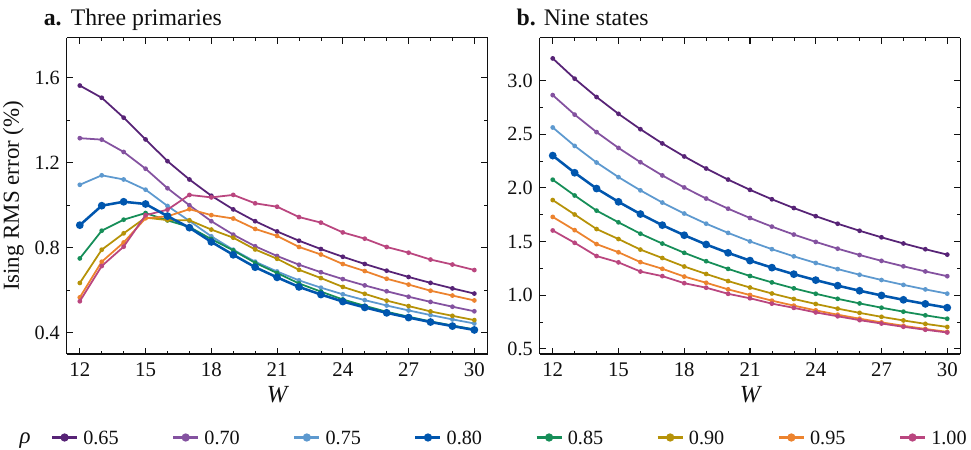}
  \caption{Ising RMS errors as functions of $W$ at fixed $\rho$ for (a) the three primaries $\sigma$, $\varepsilon$, and $T$ and (b) the same primaries together with the six descendants of $\sigma$ and $\varepsilon$ through level two.}
  \label{fig:cutoff_scan}
\end{figure}

Figure~\ref{fig:cutoff_scan} shows both Ising RMS errors for eight equally spaced values of $\rho$ from $0.65$ to $1$.
For each $\rho$, we tune $(r,g)$ at every integer $W$ from 12 to 30 using Eq.~\eqref{eq:generator-conditions}.
In each case, both errors decrease monotonically from $W=20$ to $W=30$.
At smaller $W$, however, the Ising RMS error for the three primaries is nonmonotonic in six of the eight cases.
At $\rho=0.8$, for example, it rises from $0.91\%$ at $W=12$ to a peak of $1.02\%$ at $W=14$ and then decreases monotonically.
This turning point shifts to larger $W$ as $\rho$ increases, from $W=13$ at $\rho=0.75$ to $W=19$ at $\rho=1$.
At $W=30$, the Ising RMS error for the three primaries is smallest at $\rho=0.8$, while the nine-state error continues to decrease as $\rho$ increases to $1$.

\begin{figure}
  \centering
  \includegraphics[width=.95\linewidth]{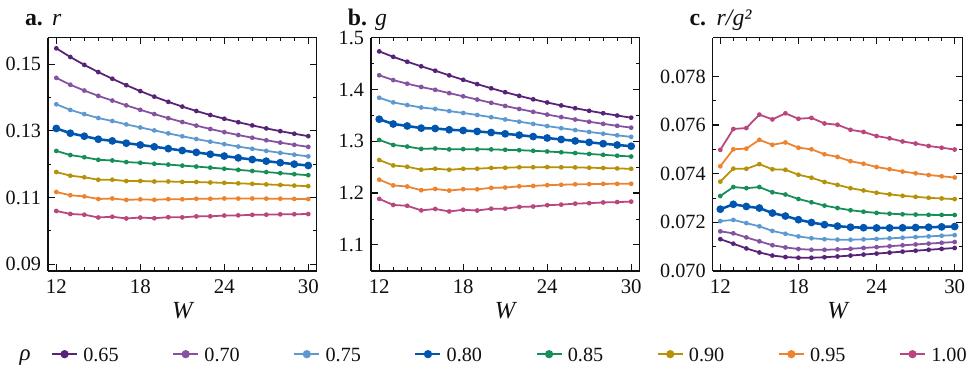}
  \caption{The dimensionless bare couplings (a) $r$ and (b) $g$ determined from conformal symmetry and (c) their ratio $r/g^2=\delta m^2/\lambda^2$.}
  \label{fig:coupling_scan}
\end{figure}

It is also interesting to study the optimal values of the dimensionless bare couplings $(r,g)$, particularly their dependence on $W$.
At fixed $\rho$, both couplings vary little with $W$ and show no sign of diverging as $W\to\infty$ (Fig.~\ref{fig:coupling_scan}).
From $W=12$ to $W=30$, $g$ changes by less than $9\%$ for all eight values of $\rho$.
Over the same range, the dimensionful coupling $\lambda=\kappa g=\rho g\sqrt{W}$ grows approximately as $\sqrt{W}$, increasing by $44\%$ to $57\%$ depending on $\rho$.
At $\rho=0.8$, $g$ decreases by only $3.9\%$, from $1.3424$ to $1.2904$, and $r$ from $0.1307$ to $0.1196$.
The ratio $r/g^2$ stays within $0.1\%$ of $0.0718$ for $22\le W\le30$.
These observations are consistent with our conjecture that the Ising CFT can be reached at finite $(r,g)$.

\section{Improving the spectrum with derivative interactions}\label{sec:extra-tuning}

At finite $W$, corrections to the conformal data arise in part from irrelevant operators in the low-energy effective Hamiltonian.
We can try to suppress these corrections by fine-tuning additional microscopic couplings.
In this section, we pursue this idea by adding two derivative interactions to the smeared Hamiltonian in Eq.~\eqref{eq:ham},
\begin{equation}
 H_4=H+\frac{1}{2\kappa}\int\frac{\mathrm{d}\Omega}{4\pi}
 \left(g_\nabla{:}\Phi^2|\nabla\Phi|^2{:}
       +g_t{:}\Phi^2(\partial_t\Phi)^2{:}\right).
 \label{eq:extra-tuning}
\end{equation}
We use the free Hamiltonian $H_0$ to define the real-time derivative $\partial_t\Phi=i[H_0,\Phi]$.
Both operators have dimension four at the free fixed point, so the factor $1/\kappa$ makes $g_\nabla$ and $g_t$ dimensionless.
We truncate the four-coupling Hamiltonian $H_4$ as in Eq.~\eqref{eq:truncation} to obtain $H_{4,W}$.

We use the same method based on conformal generators to fine-tune all four couplings, as detailed in Appendix~\ref{app:tuning}.
Figure~\ref{fig:extra_tuning}(a)--(c) shows the optimal couplings at $\rho=0.8$.
Both derivative couplings are positive throughout $12\le W\le30$.
All four dimensionless couplings $(r,g,g_\nabla,g_t)$ appear to approach finite values as $W\to\infty$, though convergence is less clear for $g_\nabla$.
At $W=30$ we obtain $(r,g,g_\nabla,g_t)=(0.09776,1.18965,0.38327,0.23006)$.

\begin{figure}
  \centering
  \includegraphics[width=.91\linewidth]{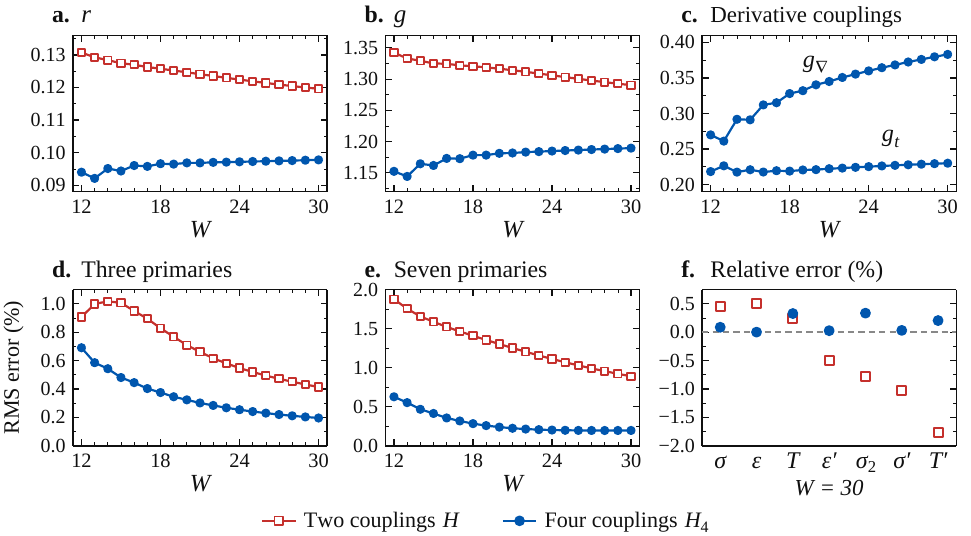}
  \caption{Optimal couplings (a)--(c) and Ising RMS errors at $\rho=0.8$ for (d) $\sigma$, $\varepsilon$, and $T$ and (e) the seven lowest primaries with $J=0$ or $J=2$. Panel (f) shows the signed relative errors at $W=30$.}
  \label{fig:extra_tuning}
\end{figure}

We now examine whether tuning the two additional couplings in $H_4$ improves agreement with the 3D Ising spectrum.
This is not obvious \emph{a priori}, since we use neither known Ising data nor the integer spacings between primaries and descendants to tune the couplings.
Using the raw gaps for both Hamiltonians, we compare the Ising RMS errors for $\sigma$, $\varepsilon$, and $T$ alone and for the seven lowest primaries with $J=0$ or $J=2$ (Table~\ref{tab:prim}).
Remarkably, both errors are smaller for $H_{4,W}$ at every $W$.
At $W=30$, they drop from $0.414\%$ to $0.196\%$ and from $0.890\%$ to $0.197\%$, respectively.
Only $\Delta_T$ moves slightly farther from its CFT value.

\begin{figure}
  \centering
  \includegraphics[width=.85\linewidth]{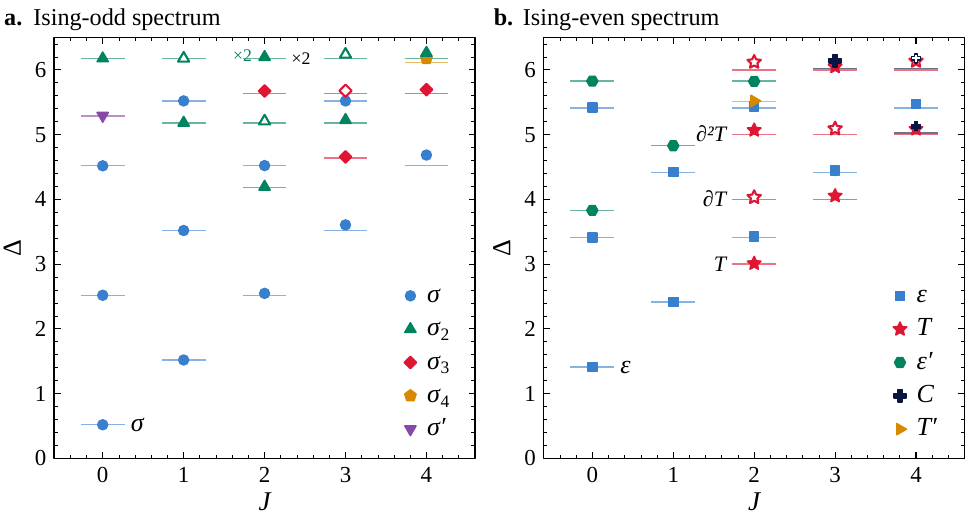}
  \caption{Spectrum of $H_{4,W}$ at $W=30$ and $\rho=0.8$, with the energy scale fixed as in Fig.~\ref{fig:spectrum}. The couplings are $(r,g,g_\nabla,g_t)=(0.09776,1.18965,0.38327,0.23006)$.}
  \label{fig:h4_spectrum}
\end{figure}

Figure~\ref{fig:h4_spectrum} shows the low-lying spectrum of $H_{4,W}$, which agrees even more closely with the 3D Ising CFT than that of $H_W$ in Fig.~\ref{fig:spectrum}.
Table~\ref{tab:h4-prim} shows the scaling dimensions of the 10 lowest primaries with $J\le4$.
Interestingly, the improvement depends strongly on the spin $J$, as shown in Table~\ref{tab:spin-errors}.

\begin{table}[htbp]
\centering
\caption{Primary scaling dimensions $\Delta$ for $H_{4,W}$ at $W=30$ and $\rho=0.8$. The couplings are $(r,g,g_\nabla,g_t)=(0.09776,1.18965,0.38327,0.23006)$. As in Table~\ref{tab:prim}, we use conformal generators to resolve mixing and compare with the bootstrap values~\cite{Chang2026Spectra}. The largest shift occurs for $C$, which mixes with the level-two spin-four descendant of $T$.}
\label{tab:h4-prim}
\small
\begin{tabular*}{.86\linewidth}{@{\extracolsep{\fill}}lrrrrr@{\%}}
\hline\hline
Primary & $J$ & $\zeta$ & $\Delta$ & $\Delta^{\rm ref}$ & \multicolumn{1}{r@{}}{Error} \\
\hline
$\sigma$ & 0 & $-$ & 0.518600 & 0.518149 & $+0.09$ \\
$\varepsilon$ & 0 & $+$ & 1.412647 & 1.412625 & $+0.002$ \\
$T$ & 2 & $+$ & 3.009843 & 3.000000 & $+0.33$ \\
$\varepsilon'$ & 0 & $+$ & 3.830634 & 3.829610 & $+0.03$ \\
$\sigma_2$ & 2 & $-$ & 4.194408 & 4.180306 & $+0.34$ \\
$\sigma_3$ & 3 & $-$ & 4.654950 & 4.637956 & $+0.37$ \\
$C$ & 4 & $+$ & 5.096625 & 5.022622 & $+1.47$ \\
$\sigma'$ & 0 & $-$ & 5.291665 & 5.289986 & $+0.03$ \\
$T'$ & 2 & $+$ & 5.520585 & 5.509343 & $+0.20$ \\
$\sigma_4$ & 4 & $-$ & 6.173242 & 6.112661 & $+0.99$ \\
\hline\hline
\end{tabular*}
\end{table}

\begin{table}[!htbp]
\centering
\caption{Ising RMS errors by spin for the raw gaps in Figs.~\ref{fig:spectrum} and~\ref{fig:h4_spectrum} at $W=30$ and $\rho=0.8$.}
\label{tab:spin-errors}
\small
\begin{tabular*}{.86\linewidth}{@{\extracolsep{\fill}}lccccc@{}}
\hline\hline
Spin $J$ & 0 & 1 & 2 & 3 & 4 \\
\hline
States & 10 & 8 & 15 & 11 & 9 \\
$H$ & 1.969\% & 2.092\% & 1.878\% & 1.755\% & 1.706\% \\
$H_4$ & 0.055\% & 0.086\% & 0.808\% & 1.306\% & 2.045\% \\
\hline\hline
\end{tabular*}
\end{table}

\section{Dependence on the double-scaling exponent}\label{sec:exponent}

In general, we can take the double-scaling limit with $\kappa=\rho W^\alpha$ at fixed $\rho>0$.
For $0<\alpha<1$, both $\kappa$ and $W/\kappa$ tend to infinity as $W\to\infty$.
A smaller $\alpha$ makes $W/\kappa$ grow faster, which should reduce truncation effects and help us recover the correct infrared physics.
On the other hand, a smaller $\alpha$ also means stronger smearing, so finite-regulator effects may decay more slowly with $W$.

For $\alpha=1/2$, the choice motivated by the fuzzy sphere, $\kappa$ and $W/\kappa$ grow at the same rate.
Our numerical results in Secs.~\ref{sec:results} and~\ref{sec:extra-tuning} strongly suggest that the double-scaling model converges to the 3D Ising CFT as $W\to\infty$.
We now ask how important field smearing is for this convergence and what happens if $\kappa$ grows linearly with $W$.

We return to the two-coupling Hamiltonian $H_W$ and set $\kappa=\infty$ at each finite $W$.
In this limit $\Phi=\phi$, and we recover conventional Hamiltonian truncation.
We tune $\delta m^2$ and $\lambda$ directly using the same conformal generator conditions as in Sec.~\ref{sec:results}.

\begin{figure}
  \centering
  \includegraphics[width=.88\linewidth]{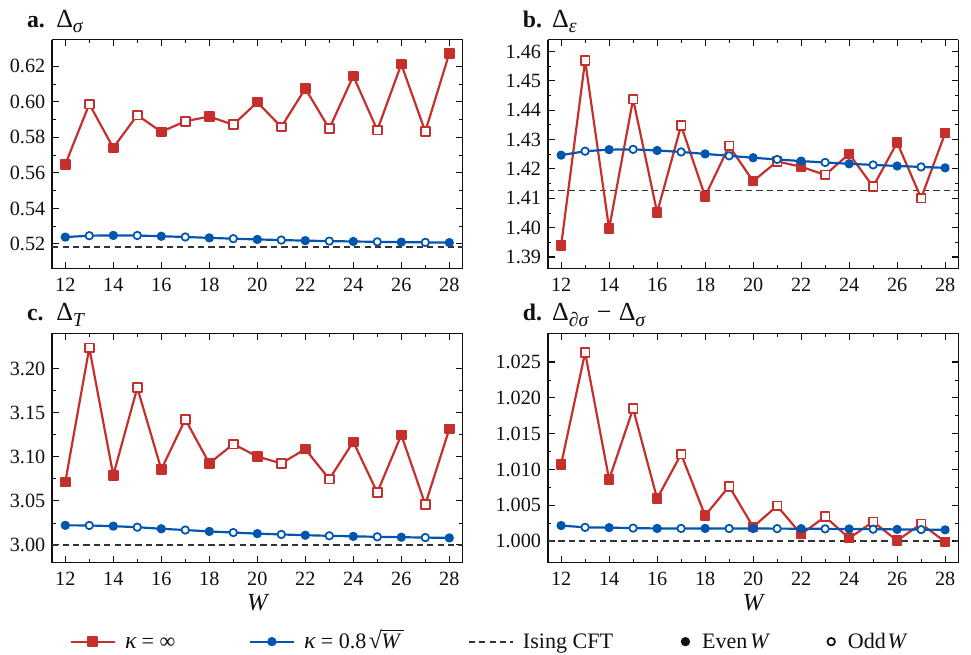}
  \caption{(a)--(c) Scaling dimensions of $\sigma$, $\varepsilon$, and $T$ with and without smearing. (d) Spacing from $\sigma$ to its first descendant. We tune both couplings at each $(W,\kappa)$. Filled (open) symbols denote even (odd) $W$. Dashed lines mark the Ising CFT values.}
  \label{fig:unsmeared}
\end{figure}

The $\kappa=\infty$ results show a pronounced even--odd effect in $\Delta_\sigma$, $\Delta_\varepsilon$, and $\Delta_T$ [Fig.~\ref{fig:unsmeared}(a)--(c)].
Over $12\le W\le28$, all three dimensions increase with $W$ for even cutoffs and decrease for odd cutoffs.
Both branches of $\Delta_\sigma$ and $\Delta_T$ stay above their Ising values, while the two branches of $\Delta_\varepsilon$ cross the Ising value in opposite directions.
With $\kappa=0.8\sqrt W$, the even--odd effect is barely visible and all three dimensions stay within $1.3\%$ of their Ising values.
The spacing between $\sigma$ and its first descendant is remarkably accurate even without smearing [Fig.~\ref{fig:unsmeared}(d)].
At $W=28$ and $\kappa=\infty$, $\Delta_\sigma=0.62726$ exceeds the Ising value by $21\%$, yet $\Delta_{\partial\sigma}-\Delta_\sigma=0.99989$.
This result suggests that the known nonlocal effects of conventional Hamiltonian truncation~\cite{Hogervorst2015Truncated,EliasMiro2020Exploring} may shift $\Delta_\sigma$ and $\Delta_{\partial\sigma}$ by nearly the same amount.

Table~\ref{tab:scaling-controls} shows how the spectrum changes as we turn on smearing at $W=28$.
Reducing $\kappa$ from $\infty$ to $0.8\sqrt{W}$ lowers the Ising RMS error for $\sigma$, $\varepsilon$, and $T$ from $12.44\%$ to $0.45\%$.
Just as $\Delta_{\partial\sigma}-\Delta_\sigma\simeq 1$, we find that the gaps from $\sigma$ and $\varepsilon$ to their higher descendants are close to integers.
We define the \emph{integer-spacing RMS error} as the RMS of $(\Delta_{\rm desc}-\Delta_{\rm prim}-n)/(\Delta_{\rm prim}+n)$ over the five independent spacings through level two.
Here $n$ is the descendant level, and we use the measured primary dimension $\Delta_{\rm prim}$.
The integer-spacing RMS error stays close to $1\%$ for all four choices of $\kappa$.

\begin{table}[htbp]
\centering
\caption{Effect of field smearing at $W=28$. We tune both couplings and diagonalize $H_W$ at each $\kappa$. We report Ising RMS errors for $\sigma$, $\varepsilon$, and $T$ alone and with the six descendants of $\sigma$ and $\varepsilon$ through level two. The last column gives the integer-spacing RMS error.}
\label{tab:scaling-controls}
\small
\begin{tabular*}{.98\linewidth}{@{\extracolsep{\fill}}lrrrrr@{}}
\hline\hline
$\kappa$ & $\Delta_\sigma$ & $\Delta_{\partial\sigma}-\Delta_\sigma$ & Three primaries & Nine states & Integer spacings \\
\hline
$\infty$ & 0.62726 & 0.99989 & 12.44\% & 8.06\% & 1.23\% \\
$W$ & 0.61232 & 0.99966 & 10.79\% & 7.00\% & 1.14\% \\
$W/2$ & 0.58058 & 0.99956 & 7.30\% & 4.73\% & 0.86\% \\
$0.8\sqrt{W}$ & 0.52070 & 1.00156 & 0.45\% & 0.96\% & 1.41\% \\
\hline\hline
\end{tabular*}
\end{table}

\begin{figure}
  \centering
  \includegraphics[width=.90\linewidth]{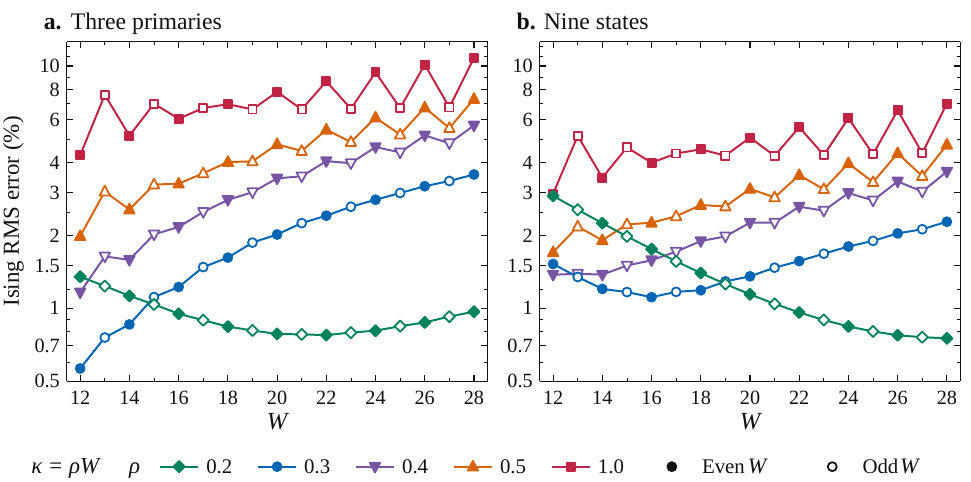}
  \caption{Ising RMS errors at $\kappa=\rho W$ for (a) $\sigma$, $\varepsilon$, and $T$ and (b) the same primaries together with the six descendants of $\sigma$ and $\varepsilon$ through level two. Lines connect consecutive values of $W$, with filled symbols for even $W$ and open symbols for odd $W$. Both vertical axes are logarithmic.}
  \label{fig:linear_scaling}
\end{figure}

We next consider linear scaling, $\kappa=\rho W$, at fixed $\rho$.
Figure~\ref{fig:linear_scaling} shows the two Ising RMS errors for five values of $\rho$, with $(r,g)$ tuned at each $W$.
The even--odd oscillations are pronounced at $\rho=1$ and $0.5$ and still visible at $\rho=0.4$.
At $\rho=0.3$, the oscillations nearly disappear, yet the three-primary error grows monotonically with $W$ and the nine-state error turns upward at $W=16$.
At $\rho=0.2$, the three-primary error rises from a minimum of $0.78\%$ at $W=22$ to $0.97\%$ at $W=28$, while the nine-state error continues to decrease.

The upturn in Fig.~\ref{fig:linear_scaling}(b) at the intermediate value $\rho=0.3$ suggests that the apparent convergence at smaller $\rho$ is only temporary.
At modest $W$, the decrease in finite-regulator effects can mask the truncation effects.
These truncation effects may persist as $W$ increases because $W/\kappa=1/\rho$ remains fixed.
In conclusion, we do not expect the model to flow to the 3D Ising CFT as $W\to\infty$ for either $\kappa=\infty$ or $\kappa=\rho W$ at fixed $\rho>0$.

\section{Discussion}\label{sec:discussion}
Inspired by the fuzzy sphere approach to 3D CFTs, we have developed field-smeared double-scaling Hamiltonian truncation for $\phi^4$ theory on $S^2$.
The key idea is to smear the quantum fields and take a double-scaling limit in which the smearing scale $\kappa$ and the energy cutoff $W$ tend to infinity together.
Even at modest $W$, we recover the low-lying conformal towers, leading scalar OPE coefficients, and two-point function of the 3D Ising CFT with high accuracy.
Although we have focused on the sphere, we can in principle apply the same construction on any spatial manifold by using its heat kernel to smear the field.

An important open question is which properties of the smearing kernel are essential for recovering the correct continuum theory.
For the heat kernel used here, we conjecture that the same 3D Ising CFT emerges at criticality in the $W\to\infty$ limit whenever $\kappa=\rho W^\alpha$ with $0<\alpha<\alpha_c$.
Our numerical results suggest that $1/2<\alpha_c<1$.
It would be very interesting to determine $\alpha_c$ analytically.
Even a rigorous proof that $\alpha_c>0$ would be a significant first step.

We conjecture that a critical line emanates from the Gaussian fixed point at $(r,g)=(0,0)$ and extends to finite values of the dimensionless bare couplings.
We expect theories on this line with $g>0$ to flow to the same nonperturbative Ising fixed point.
We could study this universality by fixing the quartic interaction strength $g$ at several positive values and tuning only the mass parameter $r$.

Even though we expect the continuum limit to be universal, the rate of convergence may depend strongly on how we smear the field and truncate the Hilbert space.
More efficient smearing and truncation schemes could allow us to reach larger system sizes and may be particularly useful for studying other, more computationally demanding QFTs.
As we saw in Sec.~\ref{sec:extra-tuning}, we can also obtain a more accurate low-lying spectrum by tuning just two additional couplings in the Hamiltonian.
Even at criticality, irrelevant perturbations generally remain.
We could suppress their leading effects by tuning more couplings, as in improved lattice Hamiltonians~\cite{Hasenbusch1999A,Hasenbusch1999Critical}.
Given a suitable renormalization group (RG) transformation, we could even use the conformal algebra to guide a systematic search for a fixed-point Hamiltonian, in the spirit of perfect lattice actions~\cite{Hasenfratz1998The}.

The same $\phi^4$ Hamiltonian also allows us to study RG flows.
With the dimensionful coupling $\lambda$ fixed and the mass tuned to criticality, varying the sphere radius $R$ should take us from the free scalar at small $\lambda R$ to the Ising CFT at large $\lambda R$.
It would be particularly interesting to compute the entropic $F$-function along this flow~\cite{Casini2012Renormalization,Liu2013A}, building on the fuzzy sphere calculation at the Ising fixed point~\cite{Hu2025Entropic}.
Moving away from criticality would also give us access to massive QFTs~\cite{Anand2021Nonperturbative,Fardelli20263d}.
By extending our calculations to highly excited states, we could study the density of states at large scaling dimensions~\cite{Benjamin2024Universal,Sachdev2024Quantum}, finite-temperature transport~\cite{Zhou2026Advancing,Katz2014Conformal}, and the emergence of hydrodynamics during thermalization~\cite{Delacretaz2020Heavy}.

An appealing feature of our construction is that we can start directly from a continuum Lagrangian.
This could help us address many open questions about the infrared behavior of QFTs.
To make progress on these questions, we shall generalize our construction to include fermions and gauge fields.
For gauge theories, a key challenge is to preserve Gauss's law under both smearing and truncation.
One particularly interesting application of our construction would be to test conjectured field theory dualities, especially those involving Chern--Simons terms~\cite{Seiberg2016A,Karch2016ParticleVortex}.
It would be interesting to generalize our construction to study conformal defects~\cite{Hu2024Solving,Zhou2024The,Billo2013Line,Lanzetta2025The,Cuomo2022Renormalization}, non-unitary CFTs~\cite{Fan2026Simulating,ArguelloCruz2026YangLee,EliasMiro2025Flowing}, and complex CFTs~\cite{Gorbenko2018WalkingA,Gorbenko2018WalkingB,Jacobsen2024Lattice,Tang2024Reclaiming}.
We could also search for interacting UV fixed points in higher dimensions, for example in 5D $SU(2)$ Yang--Mills theory~\cite{DeCesare2021FiveDimensional,Florio2021Searching}.

Finally, our construction offers a simple starting point for constructive QFT~\cite{Glimm1987Quantum}.
One traditional approach is to discretize Euclidean spacetime on a lattice and study the limit as the lattice spacing goes to zero.
For $\phi^4$ theory, however, even a finite spatial lattice leaves us with an infinite-dimensional Hilbert space because each site carries a quantum oscillator.
In the construction proposed here, the Hilbert space is finite-dimensional at every cutoff, yet space and time remain continuous and all spatial symmetries are preserved exactly.
Both the Hamiltonian and the smeared field have explicit finite matrix representations.
We can thus compute correlation functions at arbitrary separations and study their continuum limit with the insertion points held fixed.

A central question is whether a strongly coupled CFT can emerge directly in this limit.
A familiar route to such a CFT begins with an infinitesimal relevant or marginally relevant deformation of a Gaussian UV fixed point.
One first constructs the continuum QFT and then takes its infrared limit at criticality.\footnote{In 3D $\phi^4$ theory, one first removes the UV cutoff at fixed $\lambda$ with the mass tuned to criticality. On a sphere of radius $R$, the Ising CFT then emerges as $\lambda R\to\infty$.}
In contrast, our double-scaling construction may allow us to take these two limits simultaneously while keeping the dimensionless bare couplings finite and nonzero.
This could provide a nonperturbative definition of strongly coupled continuum QFTs without introducing divergent counterterms explicitly.
For $\phi^4$ theory, we could then define the 3D Ising CFT directly from a sequence of finite matrices by tuning only the mass.
We hope to prove that a local interacting CFT emerges in this limit.
It would be fascinating to see how far this idea can take us beyond CFTs, perhaps even toward a rigorous construction of four-dimensional Yang--Mills theory with a mass gap.

\begin{acknowledgments}
I thank Davide Gaiotto, Neville Rajappa, Zheng Zhou, and Wei Zhu for our collaborations and discussions on fuzzy sphere projects that shaped this paper.
I also thank Yijian Zou for sharing his then-unpublished results, which partly motivated this work.
Research at Perimeter Institute is supported in part by the Government of Canada through the Department of Innovation, Science and Industry Canada and by the Province of Ontario through the Ministry of Colleges and Universities.
This work was funded by a Simons Foundation International grant administered by the Simons Foundation [SFI-MPS-VOD-00022064-13, Y.-C.~H.] as part of the Simons Collaboration on the Virtue of Defects.

I thank OpenAI for providing access to ChatGPT through both the Simons Collaboration and the ChatGPT for Academic Researchers program.
ChatGPT 6.3 Astra wrote the code for the numerical calculations and helped me write this paper.
I take full responsibility for the code, the results, and the manuscript.

\end{acknowledgments}

\appendix
\section{Tuning with conformal generators}\label{app:tuning}

We first explain how we construct the conformal generators in Eq.~\eqref{eq:generator-conditions}.
For a CFT on the unit sphere, the dilatation generator $D$ is the integral of the energy density $\mathcal H_{\rm CFT}$, while the Hermitian combination $\Lambda_\mu\equiv P_\mu+K_\mu$ is twice its dipole moment~\cite{Fardelli2025Constructing,Fan2024Note},
\begin{equation}
 D=\int\frac{\mathrm{d}\Omega}{4\pi}\,\mathcal H_{\rm CFT}(\Omega),\qquad
 \Lambda_\mu=2\int\frac{\mathrm{d}\Omega}{4\pi}\,n_\mu\,\mathcal H_{\rm CFT}(\Omega).
 \label{eq:cft-dipole}
\end{equation}
Here $\mathbf n$ is the outward unit normal at $\Omega$.
The commutators $[D,P_\mu]=P_\mu$ and $[D,K_\mu]=-K_\mu$ then give the translation and special conformal generators,
\begin{equation}
 P_\mu=\tfrac12\bigl(\Lambda_\mu+[D,\Lambda_\mu]\bigr),\qquad
 K_\mu=\tfrac12\bigl(\Lambda_\mu-[D,\Lambda_\mu]\bigr)=P_\mu^\dagger.
 \label{eq:conformal-generators}
\end{equation}

At finite cutoff $W$, we use the rescaled Hamiltonian for $D$ and write $\Lambda_\mu$ as the dipole moment of a trial Hamiltonian density $\mathcal H_\Lambda$,
\begin{equation}
 \Lambda_\mu=\mathsf{P}_W\left(\int\frac{\mathrm{d}\Omega}{4\pi}\,n_\mu\,\mathcal H_\Lambda(\Omega)\right)\mathsf{P}_W .
 \label{eq:dipole}
\end{equation}
For $H$, we take the terms in Eq.~\eqref{eq:ham} and add a single gradient correction to the density,
\begin{equation}
 \mathcal H_\Lambda=a_0\mathcal H_0
 +\frac{a_r}{2}{:}\Phi^2{:}
 +\frac{a_g}{4!}{:}\Phi^4{:}
 +\frac{a_\nabla}{2}{:}|\nabla\Phi|^2{:}.
 \label{eq:generator-density}
\end{equation}
Here $\mathcal H_0$ is the energy density of the free conformally coupled scalar on the unit sphere.
For $H_{4}$, we replace $\mathcal H_\Lambda$ in Eq.~\eqref{eq:dipole} by
\begin{equation}
 \mathcal H_\Lambda^{(4)}=\mathcal H_\Lambda
 +\frac{a_s}{2}{:}\Phi^2|\nabla\Phi|^2{:}
 +\frac{a_t}{2}{:}\Phi^2(\partial_t\Phi)^2{:},
 \label{eq:dipole-four}
\end{equation}
with the same operator ordering as in Eq.~\eqref{eq:extra-tuning}.
We absorb the factor of two in Eq.~\eqref{eq:cft-dipole} and the powers of $\kappa$ in Eqs.~\eqref{eq:ham} and~\eqref{eq:extra-tuning} into the coefficients of the ansatz.

It is important to let these coefficients vary independently of the Hamiltonian couplings~\cite{Fardelli2025Constructing,Fan2024Note}.
To see why, consider adding $\nabla^2\mathcal O$ to the energy density, where $\mathcal O$ is any scalar operator.
This total derivative integrates to zero on the sphere.
For the dipole moment, however, integration by parts gives
\begin{equation}
 \int\frac{\mathrm{d}\Omega}{4\pi}\,n_\mu\nabla^2\mathcal O
 =\int\frac{\mathrm{d}\Omega}{4\pi}\,(\nabla^2 n_\mu)\mathcal O
 =-2\int\frac{\mathrm{d}\Omega}{4\pi}\,n_\mu\mathcal O .
 \label{eq:dipole-shift}
\end{equation}
Thus, total derivatives can shift the conformal generators without changing the Hamiltonian.

We now describe how we tune $(r,g)$ in Sec.~\ref{sec:results}.
At each trial point we diagonalize $H_W$ in the two scalar sectors of spatial parity $\eta=+1$ and set
\begin{equation}
 s=\frac{\mathcal{E}_{\Box\sigma}-\mathcal{E}_\sigma}{2},\qquad
 D=\frac{H_W-\mathcal{E}_0}{s},\qquad \Delta_\sigma=\frac{\mathcal{E}_\sigma-\mathcal{E}_0}{s}.
 \label{eq:unit}
\end{equation}
We follow the interacting branch with $\Delta_\sigma>\tfrac12$.

At fixed $(r,g)$, we determine the coefficients $\mathbf a=(a_0,a_r,a_g,a_\nabla)^{\mathsf T}$ of $\Lambda$ by solving a $4\times4$ generalized eigenvalue problem.\footnote{For $H_{4,W}$, we include $a_s$ and $a_t$ in $\mathbf a$ and solve the same generalized eigenvalue problem with six coefficients.}
We minimize deviations from the two annihilation conditions in Eq.~\eqref{eq:generator-conditions} subject to the normalization of the $\lvert \Box\sigma \rangle$ matrix element.
By rotational symmetry, we can use $\Lambda=\Lambda_\mu$ and $K=K_\mu$ for any fixed $\mu$ in the annihilation conditions.
Following Ref.~\cite{HeNDUnpublished}, we introduce exponential regulators $Q_\pm=\exp[-0.30(D-D_{\min,\pm})]$ to suppress contributions from high-energy states to these two conditions.
Here $D_{\min,\pm}$ is the lowest eigenvalue of $D$ in the $J=1$, $\eta=+1$ sector of the indicated Ising parity.

Since $\Lambda$ and $K$ are linear in $\mathbf a$, we can define two real symmetric matrices $U$ and $V$ by
\begin{equation*}
 \mathbf a^{\mathsf T}U\mathbf a
 =\frac{\lVert Q_+\Lambda\lvert 0 \rangle \rVert^2+\lVert Q_-K\lvert \sigma \rangle \rVert^2}{2\Delta_\sigma},
 \qquad
 \mathbf a^{\mathsf T}V\mathbf a
 =\langle \Box\sigma \lvert \sum_\mu\Lambda_\mu^2 \rvert \sigma \rangle.
\end{equation*}
Minimizing $\mathbf a^{\mathsf T}U\mathbf a$ at fixed $|\mathbf a^{\mathsf T}V\mathbf a|$ selects the eigenvector of $V\mathbf a=\xi U\mathbf a$ with the largest $|\xi|$.
We rescale this eigenvector to satisfy the last condition in Eq.~\eqref{eq:generator-conditions} and choose its sign so that $a_0>0$.

The third condition in Eq.~\eqref{eq:generator-conditions} enters only when we vary $(r,g)$ to minimize the full cost function
\begin{equation}
 \mathcal{C}=\frac{\lVert Q_+\Lambda\lvert 0 \rangle \rVert^2+\lVert Q_-K\lvert \sigma \rangle \rVert^2}{2\Delta_\sigma}
       +\left(\frac{\lVert \Lambda\lvert \sigma \rangle \rVert^2}{2\Delta_\sigma}-1\right)^2 .
 \label{eq:cost}
\end{equation}
Both normalization conditions use all retained vector states with no energy weighting.
We use Gauss--Newton iterations with a line search, solving the generalized eigenvalue problem anew at each trial point.

\clearpage
\renewcommand{\doibase}{https://doi.org/}
\AddToHook{env/thebibliography/begin}{\endlinechar=32\relax}
\bibliography{references}
\end{document}